\documentclass[10pt,conference]{IEEEtran}
\IEEEoverridecommandlockouts
\usepackage{amsmath,amsfonts,amssymb}
\usepackage{algorithmic}
\usepackage{algorithm}
\usepackage{array}
\usepackage{cite}
\usepackage{textcomp}
\usepackage{stfloats}
\usepackage{url}
\usepackage{verbatim}
\usepackage{graphicx}
\usepackage{siunitx}
\usepackage{bm}
\usepackage{etoolbox} 
\usepackage{xcolor}
\usepackage{microtype} 
\usepackage{caption}
\usepackage{subcaption} 
\usepackage{mathtools}
\usepackage{lipsum}

\allowdisplaybreaks 

\begin{document}
	
	\title{\parbox{1\textwidth}{\centering Beyond-Diagonal RIS Aided OFDM: Circuit-Level Optimization under Frequency-Coupling Response\\}}
	
	\author{
		{\large Ye Yuan and Shuowen Zhang}\\
		{\normalsize Department of Electrical and Electronic Engineering, The Hong Kong Polytechnic University}\\ 
		{\normalsize E-mails: joseph.yuan@connect.polyu.hk, shuowen.zhang@polyu.edu.hk}\\
		\vspace{-1cm}
		%\thanks{This work was supported in part by the National Natural Science Foundation of China (NSFC) under Grant 62471421, in part by the Hong Kong RGC Collaborative Research Fund Young Collaborative Research Grant (CRF-YCRG) under Grant PolyU C5002-23Y and PolyU C5101-25YF, and in part by the Hong Kong RGC General Research Fund (GRF) under Grant 15230022.}
	}

	\maketitle

	\begin{abstract}
	The emergence of beyond-diagonal reconfigurable intelligent surface (BD-RIS) offers superior wave manipulation over conventional diagonal RIS, but its deployment in broadband systems is critically challenged by the frequency-coupling response of practical circuits. Existing methods suffer from performance limitations due to indirect handling of complicated circuit constraints or reliance on relaxation techniques. To address this, we consider a group-connected BD-RIS aided broadband orthogonal frequency division multiplexing (OFDM) system and propose a novel algorithmic approach that directly optimizes the BD-RIS capacitance parameters. Specifically, we employ the limited-memory Broyden–Fletcher–Goldfarb–Shanno algorithm with box constraints (L-BFGS-B) to efficiently address the BD-RIS frequency-coupling constraints. Integrated within a block coordinate descent framework, this method avoids relaxation of circuit constraints and ensures physically feasible solutions. Numerical results show the superiority of our proposed algorithm over benchmark designs.
	\end{abstract}
	
	\vspace{-0.2cm}
	\section{Introduction}
	\label{sec:introduction}
	\vspace{-0.1cm}
	
	Reconfigurable intelligent surface (RIS) utilizes passive scattering elements to manipulate the propagation environment, enhancing both coverage and communication performance \cite{Wu2021Intelligent, Zhang2020Capacity, 9427474}. Recently, beyond-diagonal RIS (BD-RIS) has emerged as a promising extension of conventional diagonal RIS, where inter-connections among elements are enabled to provide a more general beyond-diagonal scattering matrix \cite{Shen2022Modeling}. 
	By offering additional degrees of freedom for electromagnetic wave manipulation and promising substantial improvements in communication performance, BD-RIS has already received extensive attention \cite{zheng2025jointtransmitbeamformingreflection, Nerini2024A, 11054049, 11230100, 9153884233, 11419105}.  
	
	Despite its potential, the design of BD-RIS in broadband communication remains highly challenging, mainly due to the inherent frequency-coupling response introduced by its practical circuit structure. Specifically, the BD-RIS scattering matrices across different frequencies are jointly determined by a common set of tunable circuit parameters, which intrinsically couple the scattering behavior across frequencies. This coupling makes the optimization problem non-trivial and distinct from conventional diagonal RIS or frequency-independent BD-RIS designs.
	
	\begin{figure}[t]
		\centering
		\includegraphics[width=0.34\textwidth]{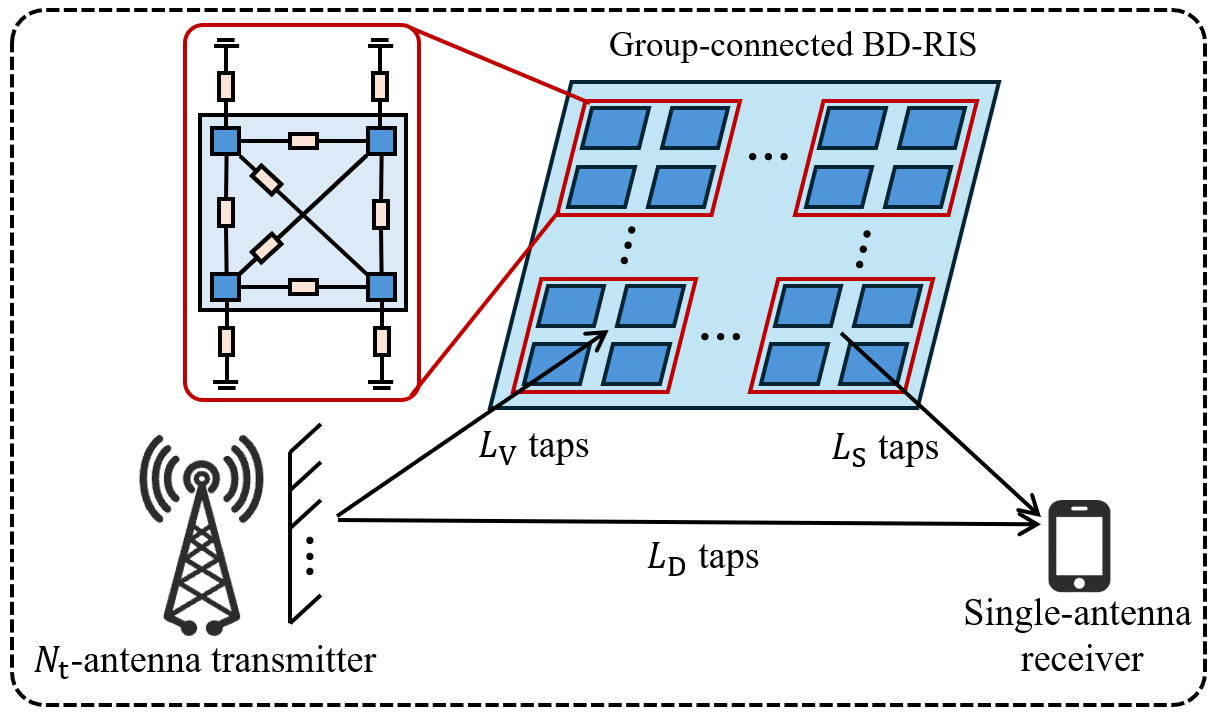} 
		\caption{Illustration of a group-connected BD-RIS aided broadband OFDM communication system.} 
		\label{system_model}
		\vspace{-0.5cm}
	\end{figure}
	
	Several related works have explored the application of BD-RIS in broadband communication \cite{Demir2024Wideband, Sena2024Beyond, Li2024Beyond, 11432603}. Most of them use indirect methods to deal with the frequency-coupling response of BD-RIS, such as assuming frequency-independent behavior \cite{Demir2024Wideband}, employing priority frequency assignment \cite{Sena2024Beyond}, or designing the linear fitting method tailored to specific configurations \cite{Li2024Beyond}.
	To systematically model and optimize the frequency-coupling response of BD-RIS, our prior work has proposed a relaxation-based alternating optimization method \cite{11432603}, where the scattering matrices are first optimized under relaxed feasibility conditions and subsequently mapped back to feasible circuit parameters. Although this approach provides a tractable solution, the relaxation step inevitably introduces a mismatch between the optimized scattering matrices and the physically realizable capacitance parameters, thereby causing communication performance loss.
	
	In this paper, we consider a multi-antenna orthogonal frequency division multiplexing (OFDM) system aided by a group-connected BD-RIS, where elements within each group are inter-connected, while elements between groups are independent. 
	Then we describe the circuit-based model that accurately captures the frequency-coupling response of the group-connected BD-RIS across multiple subcarriers. Based on this model, we formulate a joint optimization problem that maximizes the achievable rate, explicitly incorporating the frequency-coupling constraints imposed by physical circuits. 
	To directly address the proposed non-convex problem, we propose a novel algorithmic framework that directly optimizes the tunable BD-RIS capacitance parameters. We first leverage fractional programming theory to transform the original problem into a more tractable equivalent form. Subsequently, a block coordinate descent (BCD) iterative algorithm \cite{Bertsekas01031997} is employed to cyclically update each variable block until convergence. 
	
	Note that the main challenge in directly optimizing the frequency-coupling BD-RIS lies in the complex non-convex constraints between the scattering matrices and capacitance matrices. 
	To tackle this, we employ the limited-memory Broyden–Fletcher–Goldfarb–Shanno algorithm with box constraints (L-BFGS-B) \cite{LBFGSB} to directly optimize the capacitance parameters, bypassing common relaxation techniques that may lead to performance degradation.
	Numerical results validate the effectiveness of our proposed algorithm. Our method demonstrates consistent and significant performance gains over benchmark schemes based on the relaxation technique or other heuristic methods, showing the importance of the direct circuit parameters optimization for the BD-RIS aided broadband communication.
	
	%\vspace{-0.1cm}
	\section{System Model} \label{sec:system_model}
	\vspace{-0.1cm}
	We consider a broadband multiple-antenna OFDM system with \(N \geq 1\) subcarriers, indexed by \(\mathcal{N} = \{1, \ldots, N\}\). 
	As illustrated in Fig.~\ref{system_model}, a BD-RIS with $M \geq 1$ scattering elements, indexed by \(\mathcal{M} = \{1, \ldots, M\}\), is employed to enhance the communication from an \(N_\mathrm{t}\)-antenna transmitter, indexed by \(\mathcal{N}_\mathrm{t} = \{1, \ldots, N_\mathrm{t}\}\), to a single-antenna receiver.
	The transmitted signals reach the receiver through two distinct paths, i.e., the direct link and the BD-RIS aided reflected link.
	Moreover, we assume the system operates in a quasi-static block-fading channel, and our analysis focuses on a specific fading block in which all channels remain approximately constant.
	Let $L_{\mathrm{D}}$, $L_{\mathrm{V}}$, and $L_{\mathrm{S}}$ denote the numbers of delayed taps in the time-domain impulse responses for the direct link, the transmitter-RIS link, and the RIS-receiver link, respectively. Let $\bar{\bm{d}}_l^H \in \mathbb{C}^{1 \times N_\mathrm{t}}, \ \forall l \in \{0, \ldots, L_{\mathrm{D}}-1\}$, $\bar{\bm{V}}_l \in \mathbb{C}^{M \times N_\mathrm{t}}, \ \forall l \in \{0, \ldots, L_{\mathrm{V}}-1\}$, and  $\bar{\bm{s}}_l^H\in \mathbb{C}^{1\times M}, \ \forall l \in \{0, \ldots, L_{\mathrm{S}}-1\}$ denote the corresponding time-domain channels at each $l$-th tap, respectively.
	The overall impulse response of the reflected link is the convolution of $\{\bar{\bm{s}}_l^H\}_{l=0}^{L_\mathrm{S}-1}$, the time-domain response of the BD-RIS, and $\{ \bar{\bm{V}}_l\}_{l=0}^{L_\mathrm{V}-1}$.
	Thus, the overall impulse response from the transmitter to the receiver consists of at most $L_\mathrm{max} = \mathrm{max}\{L_{\mathrm{D}}, L_{\mathrm{V}} + L_{\mathrm{S}} - 1\}$ delayed taps.
	In the frequency domain, the channels for the direct link, the transmitter-RIS link, and the RIS-receiver link at each $n$-th subcarrier are given by $\bm{d}^H_n = \sum_{l=0}^{L_\mathrm{D}-1} \bar{\bm{d}}^H_le^{-j2\pi(n-1)l/N}$, $\bm{V}_n = \sum_{l=0}^{L_\mathrm{V}-1} \bar{\bm{V}}_le^{-j2\pi(n-1)l/N}$, and $\bm{s}^H_n = \sum_{l=0}^{L_\mathrm{S}-1} \bar{\bm{s}}^H_le^{-j2\pi(n-1)l/N}$, respectively.
	
	We consider a group-connected BD-RIS with a general frequency-coupling response.
	As shown in Fig.~\ref{system_model}, $M$ elements are divided into $G$ groups, indexed by $\mathcal{G} = \{1, \ldots, G\}$, and inter-connections among elements exist within each group.
	For simplicity, we consider that all groups have the same size $\bar{M} = M/G$, indexed by $\bar{\mathcal{M}} = \{1, \ldots, \bar{M}\}$. Let $\boldsymbol{\Phi}_n \in \mathbb{C}^{M \times M}$ denote the BD-RIS scattering matrix at each $n$-th subcarrier, which is a block diagonal matrix, i.e., $\boldsymbol{\Phi}_n = \mathrm{blkdiag}(\boldsymbol{\Phi}_n^1, \ldots, \boldsymbol{\Phi}_n^G)$, where $\boldsymbol{\Phi}_n^g \in \mathbb{C}^{\bar{M} \times \bar{M}}$ denotes the scattering matrix of the $g$-th group at each $n$-th subcarrier, $\forall n \in \mathcal{N}, \ \forall g \in \mathcal{G}$.
	Based on the convolution theorem, the overall effective frequency-domain channel from the transmitter to the receiver at each $n$-th subcarrier is given by $\bm{h}_n^H = \bm{d}^H_n + \bm{s}^H_n \boldsymbol{\Phi}_n \bm{V}_n, \ \forall n \in \mathcal{N}$.
	
	Let $x_n \in \mathbb{C}$ denote the transmit signal at the $n$-th subcarrier under \(\mathbb{E}[|x_n|^2] = 1\). 
	At the transmitter, $x_n$ is first precoded in the frequency domain by a transmit precoder $\bm{w}_n \in \mathbb{C}^{N_\mathrm{t} \times 1}$ under the transmit power constraint \(\sum_{n=1}^{N}\|\bm{w}_n\|^2 \leq P\), where $P$ denotes the total transmission power.
	Then, the resulting transmit signals are transformed into the time domain via the \(N\)-point inverse discrete Fourier transform (IDFT), followed by the insertion of the cyclic prefix (CP) of length $N_\mathrm{CP} \geq L_\mathrm{max}$. 
	
	At the receiver, after removing the CP and performing the $N$-point DFT, the frequency-domain received signal $y_n \in \mathbb{C}$ at the $n$-th subcarrier is given by $y_n = \bm{h}_n^H \bm{w}_n x_n + u_n$,
	where \(u_n \sim \mathcal{CN}(0, \sigma^2)\) denotes the circularly symmetric complex Gaussian (CSCG) noise with \(\sigma^2\) denoting the average receiver noise power per subcarrier. 
	We assume that perfect channel state information (CSI) is available at both the transmitter and receiver. The achievable rate in bits per second per Hertz (bps/Hz) is given by
	\vspace{-0.2cm}
	\setlength{\belowdisplayskip}{2pt}   
	\begin{align}
		r 
		= \frac{1}{N + N_\mathrm{CP}} \sum_{n=1}^{N}
		\log_2\left(
		1+
		\frac{|\bm{h}_n^H \bm{w}_n|^2}{\sigma^2}
		\right).
		\label{rate}
	\end{align}

	\vspace{-0.2cm}
	\section{Frequency-Coupling Response of BD-RIS} \label{sec:frequency_response}
	\vspace{-0.1cm}
	In this section, we model the frequency-coupling response of the BD-RIS. 
	Note that the group-connected BD-RIS comprises inter-connections with intricate admittance circuit structure in each group, based on which we model the frequency-coupling response of the group-connected BD-RIS. 
	As outlined in \cite{11432603}, we consider a lumped circuit for each tunable admittance, which consists of one fixed resistor with resistance $R$~\text{Ohm ($\Omega$)}, two fixed inductors each with inductance $L_1$ or $L_2$~\text{Henry (H)}, and one tunable capacitor.
	Let $\bm{C}^g \in \mathbb{R}^{\bar{M} \times \bar{M}}$ denote the overall tunable capacitance matrix for each $g$-th group under $\bm{C}^g = (\bm{C}^g)^T$ and $[\bm{C}^g]_{i,j} \in [c_\mathrm{min}, c_\mathrm{max}], \ \forall i,j \in \bar{\mathcal{M}}, \ \forall g \in \mathcal{G}$, where $c_\mathrm{min} \geq 0$~\text{Farad (F)} and $c_\mathrm{max} \geq 0$~\text{F} denote the minimum and maximum values of capacitance for a practical varactor diode.
	Let $f_\mathrm{c}$ and $B$ denote the central frequency of the OFDM system and the system bandwidth, respectively. The frequency of each $n$-th subcarrier is given by $f_n = f_\mathrm{c} + \frac{B}{N}(n-\frac{N+1}{2})$.
	Let \( \bar{\bm{A}}_n^g \in \mathbb{C}^{\bar{M} \times \bar{M}}\) denote the overall tunable admittance matrix of each $g$-th group at each \( n \)-th subcarrier, in which each entry can be shown to be given by
	\vspace{-0.1cm}
	\setlength{\belowdisplayskip}{2pt}  
	\begin{align}
		[\bar{\bm{A}}_n^g]_{i,j} &= \frac{1}{R + \Delta_{n,i,j}^g}+\frac{1}{j 2 \pi f_n  L_1}, 
	\end{align}
	where $\Delta_{n,i,j}^g \triangleq j 2 \pi f_n L_2 + 1/(j 2 \pi  f_n [\bm{C}^g]_{i,j})$. The real and imaginary parts of $[\bar{\bm{A}}_n^g]_{i,j}$ are given by
	\vspace{-0.1cm}
	\setlength{\belowdisplayskip}{2pt}   
	\begin{align}
		\Re\{[\bar{\bm{A}}_n^g]_{i,j}\} &= \frac{R}{R^2 + (\Delta_{n,i,j}^g)^2}, \\
		\Im\{[\bar{\bm{A}}_n^g]_{i,j}\} &= \frac{-\Delta_{n,i,j}^g}{R^2 + (\Delta_{n,i,j}^g)^2} - \frac{1}{2 \pi  f_n L_1}.
	\end{align}
	Let $\bm{A}_n^g \in \mathbb{C}^{\bar{M} \times \bar{M}}$ denote the admittance matrix of each $g$-th group at each $n$-th subcarrier, in which each entry can be shown to be given by
	\vspace{-0.2cm}
	\begin{align}
		[\bm{A}_n^g]_{i,j} =
		\begin{cases}
			\sum_{j'=1}^{\bar{M}}[\bar{\bm{A}}_n^g]_{i,j'}, & i = j,\\
			-[\bar{\bm{A}}_n^g]_{i,j}, & i \neq j. 
		\end{cases}
	\end{align}
	\looseness=-1
	According to network theory \cite{Pozar2009Microwave}, $\boldsymbol{\Phi}_n^g$ is determined by $\bm{A}_n^g$ as $\boldsymbol{\Phi}_n^g = (a_0 \bm{I}_{\bar{M}} + \bm{A}_n^g)^{-1}(a_0 \bm{I}_{\bar{M}} - \bm{A}_n^g)$,
	where $a_0 > 0$ denotes the characteristic admittance.
	Note that $\{\boldsymbol{\Phi}_n^g\}$ are coupled by a common set of capacitance matrices $\{\bm{C}^g\}_{g=1}^G$, which motivates our optimization of $\{\bm{C}^g\}_{g=1}^G$ such that the BD-RIS frequency-coupling response is catered to the frequency-domain channels for all subcarriers.
	
	\vspace{-0.1cm}
	\section{Problem Formulation and Proposed Solution} \label{sec:problem_formulation_p1}
	\looseness=-1
	In this section, we formulate the problem of jointly optimizing the tunable capacitance matrices $\{\bm{C}^g\}_{g=1}^G$ and the transmit precoders $\{\bm{w}_n\}_{n=1}^N$ to maximize the achievable rate. By dropping the constant term $\frac{1}{N + N_\mathrm{CP}}$ in \eqref{rate}, the optimization problem is formulated as
	\vspace{-0.3cm}
	\begin{align}
		\mbox{(P1)} \!  \mathop{\rm{max}}_{\{ \! \bm{C}^g \! \}_{g=1}^G, \atop \{\!\bm{w}_n \!\}_{n=1}^N} \! 
		& \sum_{n=1}^{N}
		\log_2\left(
		1+
		\frac{|\bm{h}_n^H \bm{w}_n|^2}{\sigma^2}
		\right) \notag \\
		\mathrm{s.t.} \ \,
		&\boldsymbol{\Phi}_n = \mathrm{blkdiag}(\boldsymbol{\Phi}_n^1, \ldots, \boldsymbol{\Phi}_n^G), \ \forall n \in \mathcal{N} \label{constraint_first_BD_RIS_CW_SC}\\
		& \boldsymbol{\Phi}_n^g = (a_0 \bm{I}_{\bar{M}} + \bm{A}_n^g)^{-1}(a_0 \bm{I}_{\bar{M}} -  \bm{A}_n^g), \notag \\
		&\ \forall n \in \mathcal{N}, \ \forall g \in \mathcal{G} \label{nonconvex}\\
		& [\bm{A}_n^g]_{i,j} =
		\begin{cases}
			\sum_{j'=1}^{\bar{M}}[\bar{\bm{A}}_n^g]_{i,j'}, & i = j,\\
			-[\bar{\bm{A}}_n^g]_{i,j}, & i \neq j. 
		\end{cases} \notag \\
		& \ \forall n \in \mathcal{N}, \ \forall g \in \mathcal{G}, \ \forall i,j \in \bar{\mathcal{M}} \\
		&\Re\{[\bar{\bm{A}}_n^g]_{i,j}\} \!=\! \frac{R}{R^2 \!+\! (\Delta_{n,i,j}^g)^2}, \ \forall n \in \mathcal{N},  \notag \\
		&\forall g \in \mathcal{G}, \ \forall i,j \in \bar{\mathcal{M}}\\
		&\Im\{[\bar{\bm{A}}_n^g]_{i,j}\} \!=\! \frac{-\Delta_{n,i,j}^g}{R^2 \!+\! (\Delta_{n,i,j}^g)^2} - \frac{1}{2 \pi  f_n L_1},\notag \\
		& \forall n \in \mathcal{N}, \ \forall g \in \mathcal{G}, \ \forall i,j \in \bar{\mathcal{M}} \label{nonconvex_1}\\
		&\bm{C}^g = (\bm{C}^g)^T, \ \forall g \in \mathcal{G}  \label{reciprocal}\\
		&[\bm{C}^g]_{i,j} \! \in [c_\mathrm{min}, c_\mathrm{max}] , \ \forall g \in \mathcal{G},  \forall i,j \in \bar{\mathcal{M}} \label{constraint_last_BD_RIS_CW_SC} \\     
		& \sum_{n=1}^{N}\|\bm{w}_n\|^2 \leq P. \label{constraint_precoder}
	\end{align}
	(P1) is a non-convex optimization problem because the objective function is non-concave over $\{\boldsymbol{\Phi}_n\}_{n=1}^N$ and $\{\bm{w}_n\}_{n=1}^N$, and the constraints in \eqref{nonconvex}-\eqref{nonconvex_1} can be shown to be non-convex. Moreover, $\{\boldsymbol{\Phi}_n\}_{n=1}^N$ and $\{\bm{w}_n\}_{n=1}^N$ are coupled in the objective function, and the relationship between $\{\boldsymbol{\Phi}_n\}_{n=1}^N$ and $\{\bm{C}^g\}_{g=1}^G$ is highly complex, which make (P1) more difficult to solve.  
	To tackle this challenge, we transform (P1) into a multi-block optimization problem based on fractional programming theory.
	Specifically, we first take the fractional term out of the $\mathrm{log}(\cdot)$ in the objective function of (P1). Based on the Lagrangian dual transform \cite{8314727, 8310563}, the objective function can be equivalently transformed as:
	\vspace{-0.1cm}
	\begin{align}
		\mathcal{L}_\xi = \sum_{n=1}^{N}\Big( \log_2 (1 + \xi_n) - \xi_n + \frac{(1 + \xi_n)|\bm{h}_n^H \bm{w}_n|^2}{|\bm{h}_n^H \bm{w}_n|^2 + \sigma^2} \Big), \label{obkective_P1_new_1}
	\end{align}
	\looseness=-1
	where $\boldsymbol{\xi} \triangleq [\xi_1, \ldots, \xi_N]^T \in \mathbb{R}^{N \times 1}$ denotes the introduced auxiliary variable. Note that there is still a fractional term in \eqref{obkective_P1_new_1}. We apply the quadratic transform \cite{8314727, 8310563} to transform it into a more tractable expression and reformulate \eqref{obkective_P1_new_1} as:
	\vspace{-0.2cm}
	\begin{align}
		\mathcal{L}_\tau &= \sum_{n=1}^{N}\Big( \log_2 (1 + \xi_n) - \xi_n + 2\sqrt{1+\xi_n}\Re\big\{\tau_n^*\bm{h}_n^H\bm{w}_n\big\} \notag \\
		& - |\tau_n|^2\big(|\bm{h}_n^H\bm{w}_n |^2 + \sigma^2\big) \Big), \label{obkective_P1_new_2}
	\end{align}
	where $\boldsymbol{\tau} \triangleq [\tau_1, \ldots, \tau_N]^T \in \mathbb{C}^{N \times 1}$ denotes the introduced auxiliary variable. Then, (P1) can be transformed as:
	\vspace{-0.1cm}
	\begin{align}
		\mbox{(P1-I)} \ \mathop{\rm{max}}_{\{  \bm{C}^g  \}_{g=1}^G, \{ \bm{w}_n \}_{n=1}^N, \boldsymbol{\xi}, \boldsymbol{\tau}: \eqref{constraint_first_BD_RIS_CW_SC}-\eqref{constraint_precoder}} \
		\mathcal{L}_\tau. \notag
	\end{align}
	(P1-I) is a typical multi-block problem and can be solved by the BCD iterative algorithm. 
	Specifically, we start with given appropriate initial points and iteratively update each block with other blocks fixed until convergence.

	\vspace{-0.1cm}
	\subsection{Optimal Solution of Auxiliary Variables and Transmit Precoders for (P1-I)} \label{auxiliary}
	With given $\{\bm{C}^g\}_{g=1}^G$, $\{\bm{w}_n\}_{n=1}^N$, and $\boldsymbol{\tau}$ (or $\boldsymbol{\xi}$), (P1-I) is reduced to an unconstrained convex optimization problem over $\boldsymbol{\xi}$ (or $\boldsymbol{\tau}$) and the optimal solution is given by
	\vspace{-0.1cm}
	\begin{align}
		\xi_n^\star = \frac{|\bm{h}_n^H\bm{w}_n|^2}{\sigma^2}, \ \tau_n^\star = \frac{\sqrt{1+\xi_n}\bm{h}_n^H\bm{w}_n}{|\bm{h}_n^H\bm{w}_n|^2 + \sigma^2}, \ \forall n \in \mathcal{N}. \label{update_xi_tau}
	\end{align}
	On the other hand, with given $\{\bm{C}^g\}_{g=1}^G$, $\boldsymbol{\tau}$, $\boldsymbol{\xi}$, and dropping the constant term $\sum_{n=1}^{N}(\log_2 (1 + \xi_n) - \xi_n - |\tau_n|^2\sigma^2)$ in $\mathcal{L}_\tau $, (P1-I) is reduced to the following sub-problem:
	\vspace{-0.2cm}
	\begin{align}
		\mbox{(P1-II)} \ \mathop{\rm{max}}_{\{ \bm{w}_n  \}_{n=1}^N : \eqref{constraint_precoder}} \ \sum_{n=1}^{N} \big(2\Re\big\{\hat{\bm{h}}_n^H\bm{w}_n\big\} \!-\! \bm{w}_n^H\tilde{\bm{h}}_n\tilde{\bm{h}}_n^H\bm{w}_n \big)  \notag
	\end{align}
	where $\hat{\bm{h}}_n \triangleq \sqrt{1+\xi_n}\tau_n\bm{h}_n$ and $\tilde{\bm{h}}_n \triangleq \tau_n\bm{h}_n$.
	Since the objective function is concave over $\{\bm{w}_n\}_{n=1}^N$ and the constraint \eqref{constraint_precoder} is convex, (P1-II) is a convex optimization problem, which can be solved via the standard Lagrange duality method. Specifically, we introduce an auxiliary variable $\lambda \geq 0$ for the constraint \eqref{constraint_precoder} and then obtain the optimal solution of $\{\bm{w}_n\}_{n=1}^N$ as:
	\vspace{-0.1cm}
	\begin{align}
		\bm{w}_n^\star = \Big(\tilde{\bm{h}}_n\tilde{\bm{h}}_n^H + \lambda^\star \bm{I}_{N_\mathrm{t}}\Big)^{-1} \sqrt{1+\xi_n}\tilde{\bm{h}}_n^H, \ \forall n \in \mathcal{N}, \label{update_w}
	\end{align}
	where $\lambda^\star$ can be obtained by a bisection search.
	
	\vspace{-0.1cm}
	\subsection{Solution of BD-RIS Capacitance for (P1-I)} \label{section_solve_c}
	With given $\{\bm{w}_n\}_{n=1}^N$, $\boldsymbol{\tau}$, $\boldsymbol{\xi}$, and dropping the constant term $\sum_{n=1}^{N}\big(\log_2 (1 + \xi_n) - \xi_n + 2\sqrt{1+\xi_n}\Re\{\tau_n^*\bm{d}^H_n\bm{w}_n\} - |\tau_n|^2(|\bm{d}^H_n\bm{w}_n|^2+\sigma^2)\big)$ in $\mathcal{L}_\tau $, (P1-I) is reduced to the following sub-problem:
	\vspace{-0.2cm}
	\setlength{\belowdisplayskip}{2pt}   
	\begin{align}
		\mbox{(P1-III)} \!
		\mathop{\rm{max}}_{\{\! \bm{C}^g \!\}_{g=1}^G : \atop \eqref{constraint_first_BD_RIS_CW_SC}-\eqref{constraint_last_BD_RIS_CW_SC}} \!
		\sum_{n=1}^{N}\! \Big( \! 2\Re\big\{\bar{\tau}_n\bm{s}^H_n \! \boldsymbol{\Phi}_n \! \bm{V}_n \! \bm{w}_n \! \big\} \!-\! |\tau_n\bm{s}^H_n \! \boldsymbol{\Phi}_n \! \bm{V}_n \! \bm{w}_n |^2 \! \Big) \notag
	\end{align}
	\looseness=-1
	where $\bar{\tau}_n = \sqrt{1+\xi_n}\tau_n^*-|\tau_n|^2\bm{w}_n^H\bm{d}_n$.
	(P1-III) is a non-convex optimization problem.
	For ease of expression, we introduce auxiliary variables $\bm{X}_n \triangleq \bar{\tau}_n\bm{V}_n\bm{w}_n\bm{s}_n^H$, $\bm{Y}_n \triangleq \bm{V}_n\bm{w}_n\bm{w}_n^H\bm{V}_n^H$, and $\bm{Z}_n \triangleq |\tau_n|^2\bm{s}_n\bm{s}_n^H$, then (P1-III) can be equivalently transformed as:
	\vspace{-0.2cm}
	\setlength{\belowdisplayskip}{2pt}   
	\begin{align}
		\mbox{(P1-III-eqv)} \!\!
		\mathop{\rm{max}}_{\{\! \bm{C}^g \!\}_{g=1}^G : \atop \eqref{constraint_first_BD_RIS_CW_SC}-\eqref{constraint_last_BD_RIS_CW_SC}} \!\! \sum_{n=1}^{N} \! \Big(\! 2\Re\big\{ \! \mathrm{Tr}(\boldsymbol{\Phi}_n \! \bm{X}_n)\! \big\} \!-\! \mathrm{Tr}\big(\boldsymbol{\Phi}_n \! \bm{Y}_n \! \boldsymbol{\Phi}_n^H \! \bm{Z}_n\big) \! \Big) \! \! \label{objective_cW_SC} \notag
	\end{align}
	\looseness=-1
	Note that there are quadratic terms in (P1-III-eqv), which make the BD-RIS scattering matrices of different groups couple with each other. For ease of processing, we attempt to separate the BD-RIS scattering matrix of each group from the objective function of (P1-III-eqv) and then design each group in turn. Specifically, we introduce several intermediate variables as $\bm{X}_n^g = [\bm{X}_n]_{(g-1)\bar{M}+1:g\bar{M}, (g-1)\bar{M}+1:g\bar{M}} \in \mathbb{C}^{\bar{M} \times \bar{M}}$, $\bm{Y}_n^{g,\bar{g}} = [\bm{Y}_n]_{(g-1)\bar{M}+1:g\bar{M}, (\bar{g}-1)\bar{M}+1:\bar{g}\bar{M}} \in \mathbb{C}^{\bar{M} \times \bar{M}}$, and $\bm{Z}_n^{\bar{g},g} = [\bm{Z}_n]_{(\bar{g}-1)\bar{M}+1:\bar{g}\bar{M}, (g-1)\bar{M}+1:g\bar{M}} \in \mathbb{C}^{\bar{M} \times \bar{M}}$, $\forall g, \bar{g} \in \mathcal{G}$. Then we split the objective function group-by-group as:
	\vspace{-0.1cm}
	\begin{align}
		& \sum_{n=1}^{N} \Big(\! 2\Re\big\{\mathrm{Tr}(\boldsymbol{\Phi}_n\bm{X}_n)\big\}  - \mathrm{Tr}\big(\boldsymbol{\Phi}_n\bm{Y}_n\boldsymbol{\Phi}_n^H\bm{Z}_n\big) \! \Big) =\sum_{n=1}^{N}\Big( 2\!\sum_{g=1}^{G} \notag \\
		&\Re\big\{\mathrm{Tr}(\boldsymbol{\Phi}_n^g \bm{X}_n^g) \! \big\} \!-\! \mathrm{Tr}\big(\!\sum_{g=1}^G \! \boldsymbol{\Phi}_n^g \!\sum_{\bar{g}=1}^G \! \bm{Y}_n^{g,\bar{g}}(\boldsymbol{\Phi}_n^{\bar{g}})^H\bm{Z}_n^{\bar{g},g} \big)\!\Big).
	\end{align}
	After that, we design the tunable capacitance matrix $\bm{C}^g$ for each $g$-th group with other groups fixed and (P1-III-eqv) can be reduced to the following sub-problem:
	\vspace{-0.2cm}
	\begin{align}
		\mbox{(P1-IV)} \!\! \notag \\
		\mathop{\rm{max}}_{\bm{C}^g} \ 
		& \sum_{n=1}^{N} 2\Re\big\{\mathrm{Tr}(\boldsymbol{\Phi}_n^g \tilde{\bm{X}}_n^g)\big\} \!-\! \mathrm{Tr}\big(\boldsymbol{\Phi}_n^g \bm{Y}_n^{g,g}(\boldsymbol{\Phi}_n^g)^H\bm{Z}_n^{g,g} \big) \notag \\
		\mathrm{s.t.} \ 
		& \boldsymbol{\Phi}_n^g = (a_0 \bm{I}_{\bar{M}} + \bm{A}_n^g)^{-1}(a_0 \bm{I}_{\bar{M}} - \bm{A}_n^g),\ \forall n \in \mathcal{N} \label{P1_IV_1} \\
		& [\bm{A}_n^g]_{i,j} \!=\!
		\begin{cases}
			\! \sum_{j'=1}^{\bar{M}}[\bar{\bm{A}}_n^g]_{i,j'}, & \! \! \! \! i = j,\\
			\! -[\bar{\bm{A}}_n^g]_{i,j}, & \! \! \! \! i \neq j, 
		\end{cases} \forall n \!\in\! \mathcal{N},  \forall i,j \!\in\! \bar{\mathcal{M}} \label{constraint_IV_1}\\
		&\Re\{[\bar{\bm{A}}_n^g]_{i,j}\} \!=\! \frac{R}{R^2 \!+\! (\Delta_{n,i,j}^g)^2},   \forall n \!\in\! \mathcal{N},  \forall i,j \!\in\! \bar{\mathcal{M}} \label{constraint_IV_2}\\
		&\Im\{[\bar{\bm{A}}_n^g]_{i,j}\} \!=\! \frac{-\Delta_{n,i,j}^g}{R^2 \!+\! (\Delta_{n,i,j}^g)^2} - \frac{1}{2 \pi  f_n L_1}, \forall n \in \mathcal{N}, \notag \\
		& \ \forall i,j \in \bar{\mathcal{M}} \label{constraint_IV_3}\\
		&\bm{C}^g = (\bm{C}^g)^T  \label{constraint_IV_4} \\
		& [\bm{C}^g]_{i,j} \in [c_\mathrm{min}, c_\mathrm{max}], \ \forall i,j \in \bar{\mathcal{M}}, \label{constraint_IV_5}
	\end{align}
	where $\tilde{\bm{X}}_n^g = \bm{X}_n^g-\sum_{\bar{g} \neq g}\bm{Y}_n^{g,\bar{g}}(\boldsymbol{\Phi}_n^{\bar{g}})^H\bm{Z}_n^{\bar{g},g}$.
	Note that (P1-IV) is still a non-convex optimization problem. In the following, we directly solve (P1-IV) using the L-BFGS-B. 
	
	The key challenge is to derive the analytical gradient of the objective function with respect to the capacitance matrix $\bm{C}^g$ under the box constraints in \eqref{constraint_IV_5}.
	Let $\mathcal{L}_{\mathrm{c}}$ denote the objective function of (P1-IV).
	We need to derive the gradient $\frac{\partial \mathcal{L}_{\mathrm{c}}}{\partial [\bm{C}^g]_{i,j}}$ for each entry $[\bm{C}^g]_{i,j}$, which can be obtained by the chain rule as:
	\vspace{-0.2cm}
	\begin{align}
		\frac{\partial \mathcal{L}_{\mathrm{c}}}{\partial [\bm{C}^g]_{i,j}} \!\!=\! \Re \Biggr\{ \!\! \sum_{n=1}^{N} \! \mathrm{Tr}\Big( \! 2\big(\tilde{\bm{X}}_n^g \!-\! \bm{Y}_n^{g,g}(\boldsymbol{\Phi}_n^g)^H \! \bm{Z}_n^{g,g}\big)^H \!\! \frac{\partial \boldsymbol{\Phi}_n^g}{\partial [\bm{C}^g]_{i,j}} \! \Big) \!\! \Biggr\}\!. \label{derivative_theta}
	\end{align}
	Note that the key of \eqref{derivative_theta} is to compute 
	$\tfrac{\partial \boldsymbol{\Phi}_n^g}{\partial [\bm{C}^g]_{i,j}} \in \mathbb{C}^{\bar{M} \times \bar{M}}$.
	Since $\bm{C}^g$ is symmetric, we only need to optimize the upper-triangular entries and recover the full matrix by symmetry. According to the chain rule, we can derive
	\vspace{-0.2cm}
	\begin{align}
		\frac{\partial \boldsymbol{\Phi}_n^g}{\partial [\bm{C}^g]_{i,j}} \!\!=\!\! \sum_{p,q=1}^{\bar{M}}\sum_{1\leq i \leq j \leq \bar{M}} \frac{\partial \boldsymbol{\Phi}_n^g}{\partial [\bm{A}_n^g]_{p,q}} \frac{\partial [\bm{A}_n^g]_{p,q}}{\partial [\bar{\bm{A}}_n^g]_{i,j}} \frac{\partial [\bar{\bm{A}}_n^g]_{i,j}}{\partial [\bm{C}^g]_{i,j}}.
	\end{align}
	According to \eqref{P1_IV_1}, the derivative of $\frac{\partial \boldsymbol{\Phi}_n^g}{\partial [\bm{A}_n^g]_{p,q}}$ is given by
	\vspace{-0.2cm}
	\begin{align}
		\frac{\partial \boldsymbol{\Phi}_n^g}{\partial [\bm{A}_n^g]_{p,q}} = -(a_0 \bm{I}_{\bar{M}} + \bm{A}_n^g)^{-1} \bm{E}_{p,q} (\boldsymbol{\Phi}_n^g + \bm{I}_{\bar{M}}),
	\end{align}
	where $\bm{E}_{p,q} \in \mathbb{C}^{\bar{M} \times \bar{M}}$ denotes the elementary matrix with $1$ at the $(p,q)$-th position and $0$ elsewhere, $ \forall p,q \in \bar{\mathcal{M}}$. 
	Then, according to \eqref{constraint_IV_1}, the derivative of $\frac{\partial [\bm{A}_n^g]_{p,q}}{\partial [\bar{\bm{A}}_n^g]_{i,j}}$ is
	\vspace{-0.2cm}
	\begin{align}
		\frac{\partial [\bm{A}_n^g]_{p,q}}{\partial [\bar{\bm{A}}_n^g]_{i,j}} \!=\!
		\begin{cases}
			\! 1, \!\! & \!\! i = p, p = q,  \\
			\! -1, \!\! & \!\! i = p, j = q, p \neq q, \\
			\! 0, \!\! & \!\! \mathrm{otherwise},
		\end{cases}
		\ 1 \! \leq \! i \! \leq \! j \! \leq \! \bar{M}. \label{derive_bar_A_A}
	\end{align}
	Finally, according to \eqref{constraint_IV_2} and \eqref{constraint_IV_3}, the derivative of $\frac{\partial [\bar{\bm{A}}_n^g]_{i,j}}{\partial [\bm{C}^g]_{i,j}}$ is given by
	\vspace{-0.1cm}
	\begin{align}
		\frac{\partial [\bar{\bm{A}}_n^g]_{i,j}}{\partial [\bm{C}^g]_{i,j}} 
		= \frac{- 2R\Delta_{n,i,j}^g + j \big((\Delta_{n,i,j}^g)^2 - R^2\big)}
		{2\pi f_n [\bm{C}^g]_{i,j}^2 \big(R^2 + (\Delta_{n,i,j}^g)^2\big)^2}. \label{last}
	\end{align}
	Based on the above derivation, we get the analytical expression of $\frac{\partial \mathcal{L}_{\mathrm{c}}}{\partial [\bm{C}^g]_{i,j}}$. Then, we can update $\bm{C}^g$ via the L-BFGS-B under the box constraints in \eqref{constraint_IV_5}. The overall procedure of this method to update \(\bm{C}^g\) is summarized in Algorithm~\ref{algorithm1}.
	
	\addtolength{\topmargin}{0.06in}
	
	\begin{algorithm}[t]
		\caption{BD-RIS Capacitance Design}
		\label{algorithm1}
		\begin{algorithmic}[1]
			\STATE \textbf{Input:} \(\{\boldsymbol{\Phi}_n^g\}\), \(\bm{C}^g\), \(\{f_n\}_{n=1}^N\), $R$, $L_1$, $L_2$, $c_\mathrm{min}$, $c_\mathrm{max}$.
			\WHILE{no convergence of objective (P1-IV)}
			\STATE Compute \(\{\bar{\bm{A}}_n^g\}\), \(\{\bm{A}_n^g\}\), \(\{\boldsymbol{\Phi}_n^g\}\), and \(\mathcal{L}_{\mathrm{c}}\).
			\STATE Compute gradients according to \eqref{derivative_theta}-\eqref{last}.
			\STATE Update the upper-triangular entries of $\bm{C}^{g}$ via L-BFGS-B under the box constraints in \eqref{constraint_IV_5}, and then recover the full symmetric matrix.
			\ENDWHILE
			\STATE \textbf{Output:} \(\bm{C}^g\).
		\end{algorithmic}
	\end{algorithm}

	\begin{algorithm}[t]
		\caption{BCD-based Algorithm}
		\label{algorithm_bcd}
		\begin{algorithmic}[1]
			\STATE \textbf{Input:} $\{\bm{d}_n^H\}_{n=1}^N$, $\{\bm{s}_n^H\}_{n=1}^N$, $\{\bm{V}_n\}_{n=1}^N$, $\{f_n\}_{n=1}^N$, $P$.
			\STATE Initialize $\{\bm{w}_n\}_{n=1}^N$ and $\{\bm{C}^g\}_{g=1}^G$.
			\WHILE{no convergence of (P1-I)}
			\STATE Update $\boldsymbol{\tau}$, $\boldsymbol{\xi}$, and $\{\bm{w}_n\}_{n=1}^N$ according to Section~\ref{auxiliary}.
			\FOR{$g = 1$ to $G$}
			\STATE Update $\bm{C}^g$ according to Algorithm~\ref{algorithm1}.
			\ENDFOR
			\ENDWHILE
			\STATE \textbf{Output:} $\{\bm{w}_n\}_{n=1}^N$,  $\{\bm{C}^g\}_{g=1}^G$.
		\end{algorithmic}
	\end{algorithm}

	\vspace{-0.1cm}
	\subsection{Convergence Analysis} \label{Convergence}
	%\vspace{-0.1cm}
	The convergence of the proposed BCD-based algorithm can be analytically guaranteed. Specifically, the updates for auxiliary variables \(\{\boldsymbol{\xi}, \boldsymbol{\tau}\}\) and transmit precoders \(\{\bm{w}_n\}_{n=1}^N\) are globally optimal for their respective sub-problems, each ensuring a non-decrease in the objective value. On the other hand, for the non-convex BD-RIS capacitance sub-problem, the L-BFGS-B is guaranteed to find a solution that does not decrease the objective function from its initial point. Moreover, the objective function is upper-bounded under practical constraints in \eqref{constraint_last_BD_RIS_CW_SC} and \eqref{constraint_precoder}. Thus, the proposed BCD-based algorithm, summarized in Algorithm~\ref{algorithm_bcd}, is guaranteed to converge to a finite limit.
	
	\vspace{-0.1cm}
	\subsection{Complexity Analysis} \label{Complexity}
	%\vspace{-0.1cm}
	The proposed BCD-based algorithm requires updating three blocks in each iteration, and the corresponding complexities are as follows.
	\textbf{1) Auxiliary variables:} The complexity for updating $\boldsymbol{\xi}$ and $\boldsymbol{\tau}$ via \eqref{update_xi_tau} can be shown to be $\mathcal{O}(N N_\mathrm{t})$;
	\textbf{2) Transmit precoder:} The complexity for updating $\{\bm{w}_n\}_{n=1}^N$ via \eqref{update_w} can be shown to be $\mathcal{O}(N N_\mathrm{t}^3)$;
	\textbf{3) BD-RIS capacitance:} The complexity for updating $\bm{C}^g$ for each $g$-th group via the L-BFGS-B can be shown to be $\mathcal{O}(T_{\mathrm{BFGS}} N \bar{M}^5)$, where $T_{\mathrm{BFGS}}$ denotes the maximum number of iterations of the L-BFGS-B.
	\textbf{Overall complexity:} Let $T_{\mathrm{BCD}}$ denote the maximum number of iterations of the overall BCD procedure. 
	The complexity of the proposed BCD-based algorithm is $\mathcal{O}\big(T_{\mathrm{BCD}} (N N_\mathrm{t}^3 + G T_{\mathrm{BFGS}} N \bar{M}^5) \big)$.

	\vspace{-0.1cm}
	\section{Numerical Results} \label{sec:simulation_results}
	In this section, we evaluate the performance of the proposed algorithm via numerical results.
	We set $N_{\mathrm{t}} = 4$, $f_c = 2.4~\text{GHz}$, $B = 300~\text{MHz}$, $N = 16$, and $b= \frac{B}{N} = 18.75~\text{MHz}$.
	For the number of delayed taps in each link, we set $L_{\mathrm{D}} = 4$ and $L_{\mathrm{V}} = L_\mathrm{S} = 2$.
	The CP length is set as $N_\mathrm{CP} = 4$.
	Let $\beta = \beta_0 d^{-\varepsilon}$ denote the distance-dependent path power model, with $\beta_0 = -30$~\text{dB} denoting the reference path power at reference distance $1$~\text{meter (m)}. Let $d_\mathrm{D}= 52$~\text{m}, $d_\mathrm{V}= 50$~\text{m}, and $d_\mathrm{S}= 2.5$~\text{m} denote the distance of the direct link, the transmitter-RIS link, and the RIS-receiver link, respectively. Let $\varepsilon_\mathrm{D}= 3.8$, $\varepsilon_\mathrm{V}= 2.2$, and $\varepsilon_\mathrm{S}= 2.5$ denote the corresponding path power exponents, respectively.
	Each time-domain channel coefficient is assumed to be an independent CSCG random variable with zero mean and variance following the exponential power delay profile, i.e., $[\bar{\bm{d}}_l^H]_n \sim \mathcal{CN}(0, \frac{\beta_\mathrm{D}e^{-l/(L_\mathrm{D}-1)}}{\sum_{l'=0}^{L_\mathrm{D}-1}e^{-l'/(L_\mathrm{D}-1)}}), \ \forall l \in \{0, \ldots, L_\mathrm{D}\!-\!1\}, \ \forall n \in \mathcal{N}_{\mathrm{t}}$, $[\bar{\bm{V}}_l]_n^m \sim \mathcal{CN}(0, \frac{\beta_\mathrm{V}e^{-l/(L_\mathrm{V}-1)}}{\sum_{l'=0}^{L_\mathrm{V}-1}e^{-l'/(L_\mathrm{V}-1)}}), \ \forall l \in \{0, \ldots, L_\mathrm{V}\!-\!1\}, \ \forall m \in \mathcal{M}, \ \forall n \in \mathcal{N}_{\mathrm{t}}$, and $[\bar{\bm{s}}_l^H]^m \sim \mathcal{CN}(0, \frac{\beta_\mathrm{S}e^{-l/(L_\mathrm{S}-1)}}{\sum_{l'=0}^{L_\mathrm{S}-1}e^{-l'/(L_\mathrm{S}-1)}}), \ \forall l \in \{0, \ldots, L_\mathrm{S}\!-\!1\}, \ \forall m \in \mathcal{M}$.
	We consider a noise power spectrum density of $-169~\text{dBm/Hz}$ with an additional $9~\text{dB}$ noise figure. 
	Thus, the average receiver noise power per subcarrier is $-169+9+10 \log_{10}(b) = -87.27~\text{dBm}$.
	We further set $L_1 = 2.5$~\text{nH}, $L_2 = 0.7$~\text{nH}, $R = 1$~$\Omega$, $c_\mathrm{min} = 0.1$~\text{pF}, and $c_\mathrm{max} = 10$~\text{pF}. 
	All the results are averaged over $100$ independent channel realizations.
	To initialize the BCD-based algorithm, we randomly generate $100$ sets of $\{\bm{C}^g\}_{g=1}^G$ and $\{\bm{w}_n\}_{n=1}^N$, and select the best one as the initial point.
	Specifically, we first generate $\{\bm{C}^g\}_{g=1}^G$ under the constraints in \eqref{reciprocal} and \eqref{constraint_last_BD_RIS_CW_SC} and compute the corresponding $\{\boldsymbol{\Phi}_n\}_{n=1}^N$ according to \eqref{constraint_first_BD_RIS_CW_SC}-\eqref{nonconvex_1}. Then, a classical maximum ratio transmission (MRT) precoder is employed to initialize $\{\bm{w}_n\}_{n=1}^N$, which is given by
	\vspace{-0.1cm}
	\begin{align}
		\bm{w}_n = \sqrt{\frac{P}{N}}\frac{\bm{d}^H_n + \bm{s}^H_n \boldsymbol{\Phi}_n \bm{V}_n}{\|\bm{d}^H_n + \bm{s}^H_n \boldsymbol{\Phi}_n \bm{V}_n\|}, \ \forall n \in \mathcal{N}.
	\end{align}
	
	\begin{figure}[t]
		\centering
		\includegraphics[width=0.39\textwidth]{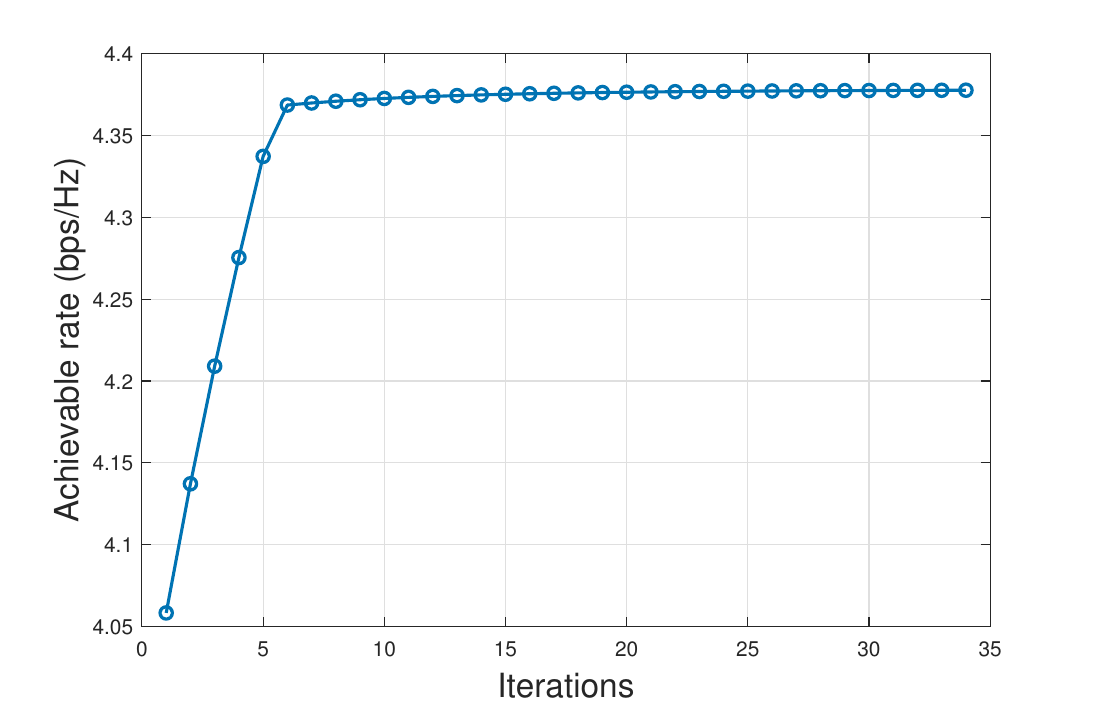} 
		\caption{Convergence behavior of the proposed BCD-based algorithm.} 
		\label{fig: Iterations}
		\vspace{-0.5cm}
	\end{figure}
	
	\begin{figure}[t]
		\centering
		\includegraphics[width=0.39\textwidth]{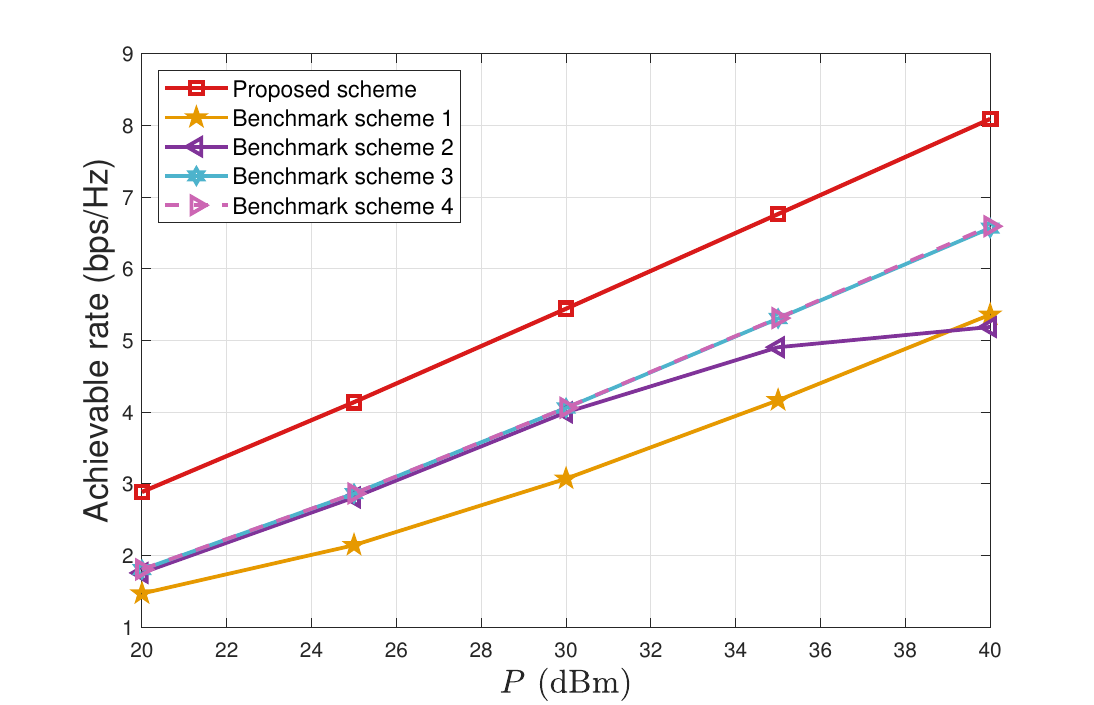} 
		\caption{Achievable rate versus transmit power.} 
		\label{fig: power}
		\vspace{-0.5cm}
	\end{figure}
	
	First, we evaluate the convergence behavior of the proposed BCD-based algorithm under $M=12$ and $P = 30~\text{dBm}$ with group size $\bar{M}=6$. Fig.~\ref{fig: Iterations} illustrates the achievable rate over iterations, showing monotonic convergence of the proposed BCD-based algorithm, which is consistent with our discussions in Section~\ref{Convergence}.
	Next, we compare the performance of the proposed scheme with the following benchmark schemes.
	\begin{itemize}
		\item \textbf{Benchmark scheme 1: Relaxation-based method.} Inspired by \cite{11432603}, we replace the constraints in \eqref{P1_IV_1}-\eqref{constraint_IV_3} with relaxed constraints on $\{\boldsymbol{\Phi}_n^g\}$, i.e., $\boldsymbol{\Phi}_n^g = (\boldsymbol{\Phi}_n^g)^T$ and $(\boldsymbol{\Phi}_n^g)^H\boldsymbol{\Phi}_n^g \preceq \bm{I}_{\bar{M}}, \ \forall n \in \mathcal{N}$. Thus, (P1-IV) is transformed into the following relaxed problem:
		\vspace{-0.2cm}
		\begin{align}
			\mbox{(P1-IV-r)} \!\! \notag \\
			\mathop{\rm{max}}_{\{\boldsymbol{\Phi}_n^g\}} \ 
			& \sum_{n=1}^{N}  2\Re\big\{ \! \mathrm{Tr}(\boldsymbol{\Phi}_n^g \tilde{\bm{X}}_n^g) \! \big\} \!-\! \mathrm{Tr}\big(\boldsymbol{\Phi}_n^g \bm{Y}_n^{g,g} (\boldsymbol{\Phi}_n^g)^H \! \bm{Z}_n^{g,g} \big) \notag \\ 
			\mathrm{s.t.} \  \,
			& \boldsymbol{\Phi}_n^g = (\boldsymbol{\Phi}_n^g)^T, \ \forall n \in \mathcal{N} \\ 
			& (\boldsymbol{\Phi}_n^g)^H\boldsymbol{\Phi}_n^g \preceq \bm{I}_{\bar{M}}, \ \forall n \in \mathcal{N}.
		\end{align}
		\looseness=-1
		Note that (P1-IV-r) is a convex optimization problem, which can be solved via the interior-point method or CVX \cite{cvx}. Then we optimize $\{\bm{w}_n\}_{n=1}^N$ and $\{\boldsymbol{\Phi}_n^g\}$ iteratively and then adopt the approach proposed in \cite[Section V-C]{11432603} to construct the feasible solution to $\{\bm{C}^g\}_{g=1}^G$.
		\item \textbf{Benchmark scheme 2: Random capacitance method.} In this scheme, we randomly generate $\{\bm{C}^g\}_{g=1}^G$ under $\bm{C}^g = (\bm{C}^g)^T$ and $[\bm{C}^g]_{i,j} \in [c_\mathrm{min}, c_\mathrm{max}], \ \forall g \in \mathcal{G}, \ \forall i,j \in \bar{\mathcal{M}}$. Then we obtain the achievable rate by optimizing $\{\bm{w}_n\}_{n=1}^N$. 
		\item \textbf{Benchmark scheme 3: Maximum capacitance method.} In this scheme, we  generate $\{\bm{C}^g\}_{g=1}^G$ with $[\bm{C}^g]_{i,j} = c_\mathrm{max}, \ \forall g \in \mathcal{G}, \ \forall i,j \in \bar{\mathcal{M}}$. Then we obtain the achievable rate by optimizing $\{\bm{w}_n\}_{n=1}^N$. 
		\item \textbf{Benchmark scheme 4: Minimum capacitance method.} In this scheme, we  generate $\{\bm{C}^g\}_{g=1}^G$ with $[\bm{C}^g]_{i,j} = c_\mathrm{min}, \ \forall g \in \mathcal{G}, \ \forall i,j \in \bar{\mathcal{M}}$. Then we obtain the achievable rate by optimizing $\{\bm{w}_n\}_{n=1}^N$.
	\end{itemize}

	\begin{figure}[t]
		\centering
		\includegraphics[width=0.39\textwidth]{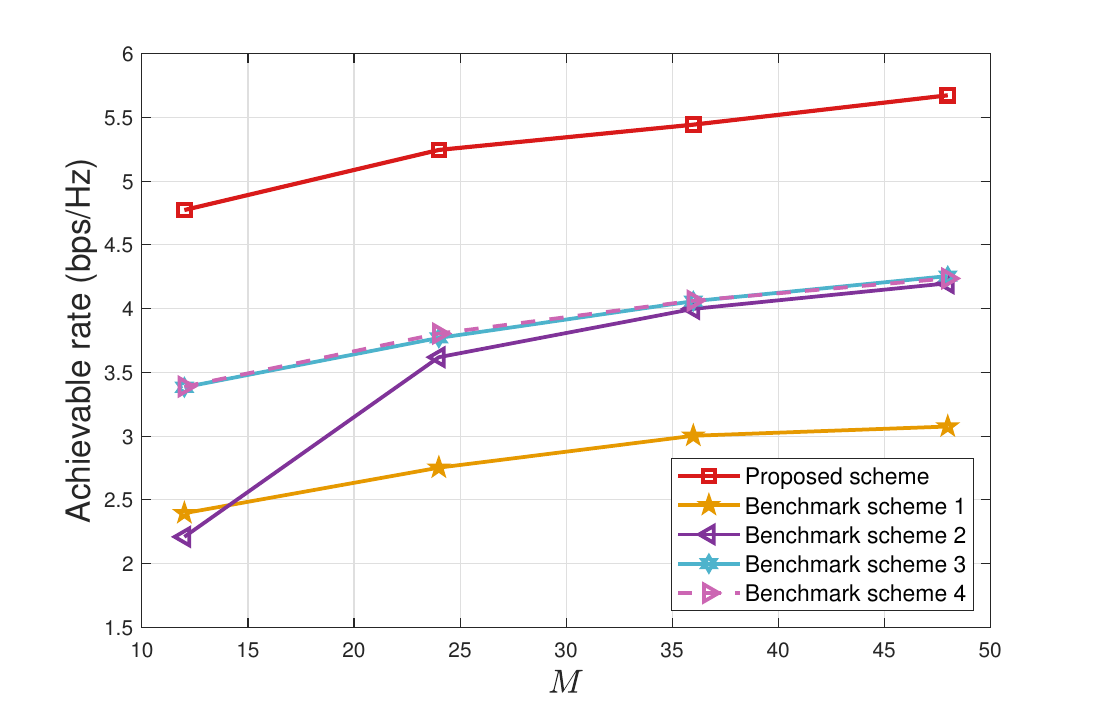} 
		\caption{Achievable rate versus number of BD-RIS elements.} 
		\label{fig: M}
		\vspace{-0.5cm}
	\end{figure}
	
	\begin{figure}[t]
		\centering
		\includegraphics[width=0.39\textwidth]{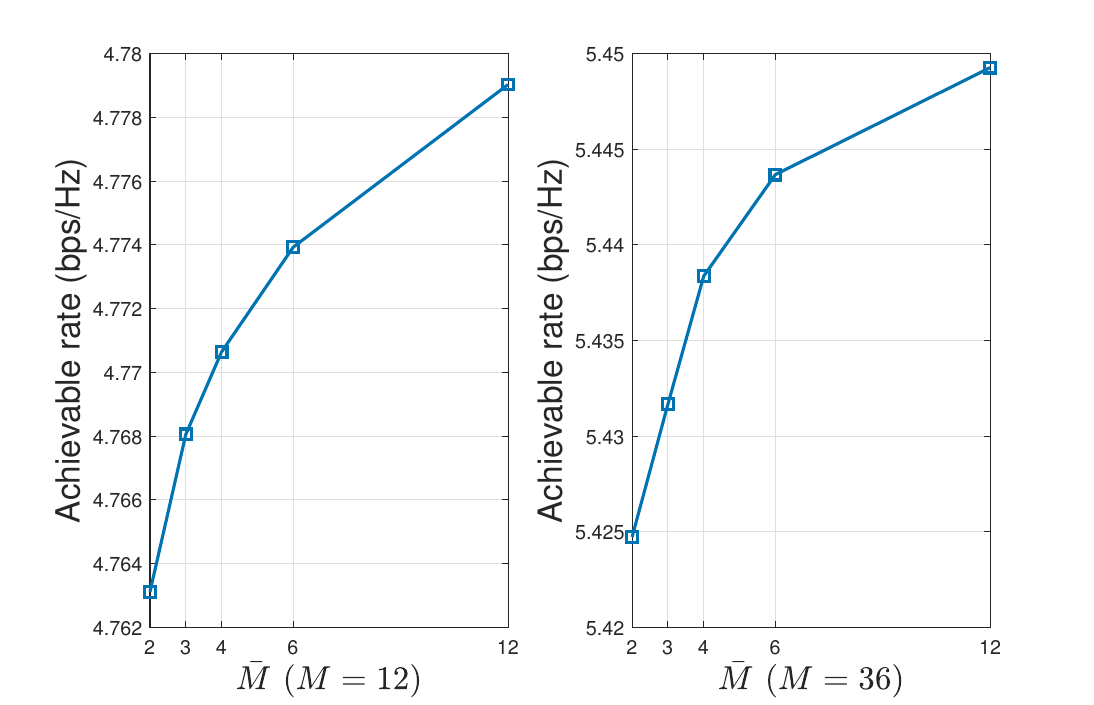} 
		\caption{Achievable rate versus group size of group-connected BD-RIS.} 
		\label{fig: group_size}
		\vspace{-0.5cm}
	\end{figure}

	In Fig.~\ref{fig: power}, we compare the achievable rates of all schemes versus the transmit power $P$ under $M = 36$ and $\bar{M}=6$. 
	It is observed that the proposed scheme achieves obviously higher performance than the benchmark schemes 2–4, which demonstrates the superiority of the proposed algorithm and the importance of optimizing $\{\bm{C}^g\}_{g=1}^G$.
	In comparison, the performance of benchmark scheme 1 is significantly inferior to the proposed scheme, and even to some extent inferior to benchmark schemes 2–4.
	This performance degradation may be because benchmark scheme 1 fails to directly optimize $\{\bm{C}^g\}_{g=1}^G$, but instead first optimizes the relaxed variables $\{\boldsymbol{\Phi}_n^g\}$ and then constructs $\{\bm{C}^g\}_{g=1}^G$, where the additional transformation step may cause considerable performance loss. In contrast, our proposed algorithm directly optimizes $\{\bm{C}^g\}_{g=1}^G$ via L-BFGS-B, thus avoiding additional performance loss. \looseness=-1

	Furthermore, we show in Fig.~\ref{fig: M} the achievable rates of all schemes versus $M$ under $P = 30~\text{dBm}$ and $\bar{M}=6$. 
	It is observed that the achievable rates of all schemes increase with $M$, and the proposed scheme achieves the highest performance at all values of $M$.

	In Fig.~\ref{fig: group_size}, we compare the achievable rate of the proposed scheme versus the different group size $\bar{M}$ for the group-connected BD-RIS under $P = 30~\text{dBm}$ and with $M \in \{12, 36\}$.
	It can be observed that the achievable rate for different values of $M$ increases with $\bar{M}$. This trend aligns with the principle that the more complex group-connected BD-RIS circuit architecture, characterized by the larger group size, can provide greater wave manipulation capabilities, thereby enhancing communication performance.

	\vspace{-0.1cm}
	\section{Conclusions} \label{sec:conclusion}
	%\vspace{-0.01cm}
	\looseness=-1
	This paper addressed the critical challenge of optimizing frequency-coupling BD-RIS in broadband OFDM systems. Moving beyond the existing relaxation-based approach, we developed a framework centered on direct optimization of BD-RIS circuit parameters. We modeled the frequency-coupling response of the group-connected BD-RIS and formulated the achievable rate maximization problem under practical non-convex circuit constraints. The proposed algorithm effectively handled the challenging constraints via the L-BFGS-B within the BCD framework, ensuring physically feasible solutions and avoiding the performance-limited relaxation. Numerical results validated the superiority of the proposed design, demonstrating the importance of directly optimizing BD-RIS circuit parameters in broadband communication.

	\vspace{-0.1cm}
	\bibliographystyle{IEEEtran}
	\bibliography{reference}

\end{document}